\documentclass[prd,twocolumn,floatfix,amsmath,nofootinbib,amssymb,floatfix]{revtex4}
\usepackage{graphicx,color,dcolumn,booktabs,bm}
\usepackage{longtable,lscape}
\usepackage{pdfpages}
\usepackage{txfonts}
\usepackage{overpic}
\usepackage{amssymb}
\usepackage{makecell}
\usepackage{indentfirst}
\usepackage{feynmf}   
\usepackage{slashed}  
\usepackage{cases}
\usepackage{color}
\usepackage{multirow}
\usepackage{makecell}
\usepackage{threeparttable}
\usepackage{epstopdf}
\usepackage{enumerate}
\usepackage{diagbox}
\usepackage{graphicx,color,dcolumn,booktabs,bm}
\usepackage[colorlinks,
            citecolor=blue,
            anchorcolor=red,
            menucolor=red,
            linkcolor=red,
            filecolor=red,
            runcolor=red,
            urlcolor=blue,
            frenchlinks=red]{hyperref}
\usepackage{tikz}

\begin{document}

\title{Threshold structure and angular distribution of $\psi(3686)\to J/\psi\,\pi^{0}\pi^{0}$ in the chiral unitary approach}

\author{Xue-Yi Chen$^{1}$}

\author{Zhong-Yu Wang$^{1}$}
\email{zhongyuwang@gzu.edu.cn}

\author{Zhe Liu$^{2}$}
\email{101300789@seu.edu.com}

\author{Xiang Liu$^{3,4,5,6,7}$}
\email{xiangliu@lzu.edu.cn}

\affiliation{
$^1$College of Physics, Guizhou University, Guiyang 550025, China \\
$^2$School of Physics, Southeast University, Nanjing 210094, China\\
$^3$School of Physical Science and Technology, Lanzhou University, Lanzhou 730000, China \\
$^4$Lanzhou Center for Theoretical Physics, Key Laboratory of Theoretical Physics of Gansu Province, Lanzhou University, Lanzhou 730000, China \\
$^5$Key Laboratory of Quantum Theory and Applications of MoE, Lanzhou University, Lanzhou 730000, China \\
$^6$MoE Frontiers Science Center for Rare Isotopes, Lanzhou University, Lanzhou 730000, China \\
$^7$Research Center for Hadron and CSR Physics, Lanzhou University and Institute of Modern Physics of CAS, Lanzhou 730000, China
}

\date{\today}

\begin{abstract}
We investigate the decay $\psi(3686)\to J/\psi\,\pi^0\pi^0$ within the chiral unitary approach, motivated by the threshold enhancement recently observed by the BESIII Collaboration.
The decay amplitude contains two production sources with the relative meson-pair weights fixed by light-flavor $\mathrm{SU}(3)$ symmetry, and it incorporates coupled-channel $S$-wave final-state interactions.
With the relative strength and phase of the two sources fixed from the charged channel, adjusting only the overall normalization reproduces the neutral enhancement and the subsequent dip.
We also examine an alternative parametrization with real production coefficients that are linear in the dipion invariant mass squared.
The amplitude is then extended to include a dipion $D$-wave term, with the kinematic dependence of the leading chiral interaction retained.
This parametrization describes well both the full $\pi^0\pi^0$ invariant mass spectrum and the pion angular distribution.
Our results support an explanation of the threshold structure through the interference between the two production amplitudes together with final-state interactions, without requiring an additional resonance.
\end{abstract}

\maketitle

\newpage

\section{Introduction}\label{sec:Introduction}

Hadronic transitions between heavy quarkonium states probe the interaction of a heavy quark--antiquark pair with soft gluon fields in the nonperturbative regime of the strong interaction~\cite{Gottfried:1977gp,Yan:1980uh}.
In $\psi(3686)\to J/\psi\,\pi\pi$, the dipion invariant mass is at most $0.589~\mathrm{GeV}$, making this decay well suited to studying low-energy $\pi\pi$ interactions.
The $\pi^0\pi^0$ system is restricted to isospin zero, its low-energy $S$-wave scattering amplitude is well constrained by chiral symmetry and $\pi\pi$ scattering data~\cite{Colangelo:2001df}.
In the quantum chromodynamics (QCD) multipole expansion, the leading contribution to this decay arises from the two successive chromoelectric dipole interactions of the $c\bar c$ pair.
The two soft gluons emitted in this process subsequently hadronize into a pion pair~\cite{Kuang:2006me,Voloshin:2007dx,Eichten:2007qx,Brambilla:2010cs}.
Independent information on $\pi\pi$ scattering can therefore be used to incorporate pion rescattering in the final state when extracting the production amplitude from the measured dipion spectrum~\cite{Chen:2019hmz}.

Earlier measurements of $\psi(3686)\to J/\psi\,\pi\pi$ established the branching fractions for the $\pi^+\pi^-$ and $\pi^0\pi^0$ modes~\cite{Abrams:1975zp,Hilger:1975rd,FermilabE760:1997vua,E835:2000uym,BES:2002psd,BES:2004fip,Andreotti:2005pf,CLEO:2005efp,CLEO:2008kwj,BESIII:2013csc} and determined the dipion mass spectra in both channels~\cite{BES:1999guu,BES:2006eer,LHCb:2012geo,ATLAS:2016kwu}.
Using a sample of $2.71\times10^9$ $\psi(3686)$ decays, the BESIII Collaboration observed a narrow peak just above threshold in the $\pi^+\pi^-$ invariant mass spectrum, followed by a pronounced minimum near $0.30~\mathrm{GeV}$~\cite{BESIII:2025ozb}.
More recently, the BESIII Collaboration observed a similar pattern of a threshold enhancement followed by a dip in the $\pi^0\pi^0$ invariant mass spectrum of $\psi(3686)\to J/\psi\,\pi^0\pi^0$, with the enhancement reaching a statistical significance exceeding $10\sigma$~\cite{BESIII:2026dks}.
A Breit--Wigner fit to the enhancement in the neutral channel gave $M=274.3\pm2.1_{\rm stat}\pm0.6_{\rm syst}~\mathrm{MeV}$ and $\Gamma=17.1\pm1.5_{\rm stat}\pm0.5_{\rm syst}~\mathrm{MeV}$~\cite{BESIII:2026dks}.
The neutral channel provides a further test of the origin of this structure, since the accessible dipion mass range covers the $\pi^+\pi^-$ threshold region, allowing the effects of $\pi^+\pi^-\to\pi^0\pi^0$ rescattering to be investigated.
The BESIII Collaboration also measured the neutral pion angular distribution, which provides information on the partial wave composition of the dipion system~\cite{BESIII:2026dks}.

Several theoretical explanations of the threshold structure have been proposed.
In both BESIII analyses, a QCD multipole expansion model incorporating pion rescattering and $S$-$D$ mixing of the initial $\psi(3686)$ provided a better description of the threshold region than the chiral parametrizations that were tested~\cite{BESIII:2025ozb,BESIII:2026dks}.
For the charged decay, the Lanzhou group previously employed a chiral unitary approach to describe the $S$-wave final-state interactions in the coupled $\pi\pi$, $K\bar K$, and $\eta\eta$ channels~\cite{Wang:2025kcy}.
The observed threshold enhancement and the subsequent dip were reproduced through interference between two Okubo-Zweig-Iizuka (OZI) suppressed production amplitudes, with meson rescattering treated within the same framework.
In this calculation, neither production mechanism alone produces the observed structure.
An analysis using dispersion relations to describe $\pi\pi$ rescattering showed that chiral contact terms can reproduce the threshold enhancement, with a helicity-flip amplitude playing an important role in the formation of the dip~\cite{Chen:2025jip}.
Its inclusion of virtual $Z_c(3900)$ exchange led to only a modest improvement in the fit.
Ref.~\cite{Gong:2026nwd} developed a spin density matrix framework for polarization transfer in $\psi(3686)\to J/\psi\,\pi\pi$, demonstrating that the initial polarization is retained in the pure $S$-wave limit and quantifying the deviations induced by $D$-wave contributions.

Motivated by the recent BESIII measurement~\cite{BESIII:2026dks}, we extend our previous analysis~\cite{Wang:2025kcy} to the decay $\psi(3686)\to J/\psi\,\pi^0\pi^0$ within the chiral unitary approach~\cite{Oller:1997ti,Oller:1997ng,Oller:1998hw,Oller:1998zr,Oller:2000ma}.
In this framework, flavor $\mathrm{SU}(3)$ symmetry fixes the relative weights of meson pairs in each of the two OZI-suppressed production sources, while $S$-wave final-state interactions are incorporated in the coupled isoscalar $\pi\pi$, $K\bar K$, and $\eta\eta$ channels.
Once the overall normalization is adjusted, the parameters determined from the charged decay already reproduce both the peak and the dip in the neutral mass spectrum.
To describe the unfolded $\pi^0\pi^0$ invariant mass spectrum and the pion angular distribution simultaneously, we further introduce energy-dependent production coefficients for the $S$ and $D$ waves, with the $D$-wave term retaining the kinematic dependence of the leading chiral amplitude~\cite{Chen:2015jgl,Chen:2019gty,Chen:2019hmz}.
This parametrization describes both observables well: the structure near threshold is reproduced by the $S$-wave amplitude, while the $D$-wave contribution accounts for the deviation of the angular distribution from a constant.

The remainder of this paper is organized as follows.
In Sec.~\ref{sec:Formalism}, we present the theoretical framework, including the chiral unitary amplitudes for the $\pi\pi$ final-state interaction in coupled channels and the construction of the decay amplitude for $\psi(3686)\to J/\psi\,\pi^0\pi^0$.
In Sec.~\ref{sec:Numerical results}, we show the numerical results for the $\pi^0\pi^0$ invariant mass spectrum and the angular distribution with the $D$-wave contribution taken into account.
A summary and discussion are given in Sec.~\ref{sec:Summary}.

\section{Theoretical framework}\label{sec:Formalism}

In this section, we present the theoretical formalism for the decay $\psi(3686)\to J/\psi\,\pi^0\pi^0$.
We extend our analysis of the charged channel $\psi(3686)\to J/\psi\,\pi^+\pi^-$~\cite{Wang:2025kcy} to the neutral channel recently measured by the BESIII Collaboration~\cite{BESIII:2026dks}.
As in the charged channel, we use the chiral unitary approach to account for final-state interactions between the two pseudoscalar mesons in the dipion $S$-wave amplitude.

With the initial $\psi(3686)$ described as a $c\bar c$ state, only two OZI-suppressed production mechanisms contribute to the $J/\psi\,\pi\pi$ final state in the framework of Ref.~\cite{Wang:2025kcy}.
We neglect $J/\psi$-pion rescattering because of its OZI suppression and include final-state interactions only between the two pseudoscalar mesons.
In each production mechanism, light-flavor $\mathrm{SU}(3)$ symmetry fixes the relative weights of the pseudoscalar meson pairs produced together with the $J/\psi$.
The observed $\pi^0\pi^0$ pair can be produced directly at the decay vertex or formed through rescattering of the initially produced meson pair.

The quark content of the two production mechanisms is described by the matrix $\mathcal{Q}_{ij}=q_i\bar q_j$, with $q=(u,d,s,c)^{\mathsf T}$ and $\mathcal{Q}_{44}=c\bar c$.
The corresponding flavor structures are $\mathcal{Q}_{44}\operatorname{Tr}(\mathcal{Q}^2)$ and $\mathcal{Q}_{44}[\operatorname{Tr}(\mathcal{Q})]^2$.
At the meson level, the pseudoscalar and vector fields are represented in the same flavor basis by the matrices $P$ and $V^\mu$, respectively, following the conventions of Ref.~\cite{Aceti:2014uea},
\begin{equation}
P=\begin{pmatrix}
\frac{\eta}{\sqrt{3}}+\frac{\eta'}{\sqrt{6}}+\frac{\pi^0}{\sqrt{2}} & \pi^+ & K^+ & \bar D^0 \\
\pi^- & \frac{\eta}{\sqrt{3}}+\frac{\eta'}{\sqrt{6}}-\frac{\pi^0}{\sqrt{2}} & K^0 & D^- \\
K^- & \bar K^0 & -\frac{\eta}{\sqrt{3}}+\sqrt{\frac{2}{3}}\,\eta' & D_s^- \\
D^0 & D^+ & D_s^+ & \eta_c
\end{pmatrix},
\label{eq:neutral-pseudoscalar-matrix}
\end{equation}
\begin{equation}
V^\mu=\begin{pmatrix}
\frac{\omega+\rho^0}{\sqrt{2}} & \rho^+ & K^{*+} & \bar D^{*0} \\
\rho^- & \frac{\omega-\rho^0}{\sqrt{2}} & K^{*0} & D^{*-} \\
K^{*-} & \bar K^{*0} & \phi & D_s^{*-} \\
D^{*0} & D^{*+} & D_s^{*+} & J/\psi
\end{pmatrix}^{\!\mu}.
\label{eq:neutral-vector-matrix}
\end{equation}
In terms of the meson fields, the two production operators read
\begin{equation}
\mathcal{H}_1^\mu=(V^\mu)_{44}\operatorname{Tr}(P^2), \qquad \mathcal{H}_2^\mu=(V^\mu)_{44}[\operatorname{Tr}(P)]^2 .
\label{eq:neutral-production-operators}
\end{equation}
Using $(V^\mu)_{44}=J/\psi^\mu$, we expand the flavor traces and retain the meson pairs included in the rescattering calculation to obtain
\begin{align}
\mathcal{H}_1^\mu &= J/\psi^\mu\bigl(2\pi^+\pi^-+\pi^0\pi^0+2K^+K^-+2K^0\bar K^0+\eta\eta\bigr), \label{eq:neutral-source-one}\\
\mathcal{H}_2^\mu &= \tfrac{1}{3}J/\psi^\mu\,\eta\eta . \label{eq:neutral-source-two}
\end{align}
The first operator contributes to $\pi^0\pi^0$ production both directly and through meson rescattering, while the second contributes through $\eta\eta\to\pi^0\pi^0$.

\begin{figure}[htbp]
\centering
\includegraphics[width=1.0\linewidth]{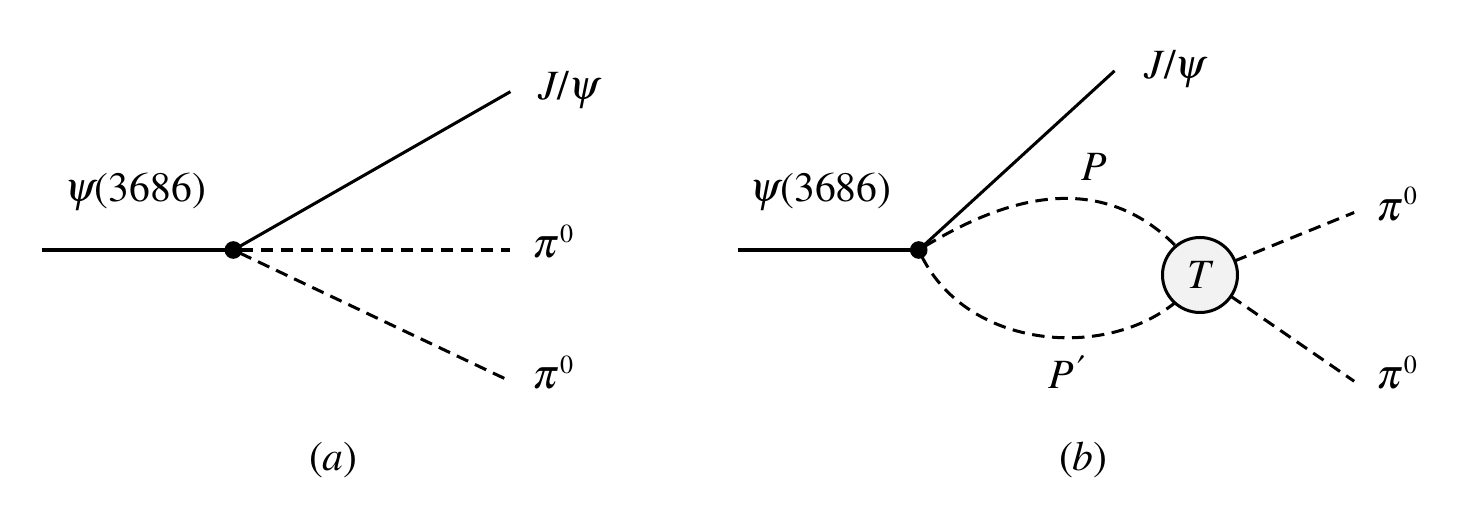}
\caption{Schematic diagrams for the decay $\psi(3686)\to J/\psi\,\pi^0\pi^0$: (a) direct production and (b) production through rescattering of an intermediate pseudoscalar meson pair $PP'$.
The intermediate meson pair can be $\pi^+\pi^-$, $\pi^0\pi^0$, $K^+K^-$, $K^0\bar K^0$, or $\eta\eta$.
The shaded circle denotes the scattering amplitude $T$.}
\label{fig:production}
\end{figure}

The direct and rescattering diagrams in Fig.~\ref{fig:production} give the reduced $S$-wave amplitude from the first production source as
\begin{equation}
t_1(s)=2+\sum_{i=1}^{5}h_i^{(1)}G_i(s)T_{i1}(s).
\label{eq:neutral-t1}
\end{equation}
Here, $s=M_{\pi^0\pi^0}^{2}$ is the squared invariant mass of the neutral pion pair, and the channel indices follow the ordering in Eq.~\eqref{eq:neutral-source-one}.
For the identical meson channels, the scattering amplitudes are defined with the normalized states $|\pi^0\pi^0\rangle/\sqrt{2}$ and $|\eta\eta\rangle/\sqrt{2}$.
The coefficients include the flavor weights of $\mathcal{H}_1^\mu$, the normalization factors for the intermediate meson pairs, and the conversion to the physical $\pi^0\pi^0$ final state:
\begin{equation}
h_1^{(1)}=h_3^{(1)}=h_4^{(1)}=2\sqrt{2}, \qquad h_2^{(1)}=h_5^{(1)}=2.
\label{eq:neutral-source-weights-one}
\end{equation}
The second production source has no direct contribution to the neutral pion pair and enters through the rescattering diagram in Fig.~\ref{fig:production}(b):
\begin{equation}
t_2(s)=\sum_{i=1}^{5}h_i^{(2)}G_i(s)T_{i2}(s).
\label{eq:neutral-t2}
\end{equation}
The corresponding coefficients are
\begin{equation}
h_1^{(2)}=h_2^{(2)}=h_3^{(2)}=h_4^{(2)}=0, \qquad h_5^{(2)}=\frac{2}{3}.
\label{eq:neutral-source-weights-two}
\end{equation}
Thus, only the $\eta\eta$ intermediate state contributes to $t_2(s)$.
In these expressions, $G_i(s)$ is the two-meson loop function in channel $i$, and $T_{i2}(s)$ is the $S$-wave scattering amplitude from the channel $i$ into $\pi^0\pi^0$.
A detailed discussion of the loop functions and scattering amplitudes is presented below.
Combining the two sources, we write the total reduced amplitude as
\begin{equation}
t(s)=N\left[t_1(s)+r e^{i\phi}t_2(s)\right].
\label{eq:neutral-decay-amplitude}
\end{equation}
The three real parameters $N$, $r$, and $\phi$ specify the overall normalization, the relative strength of the second source, and its phase relative to the first source, respectively.
The relative phase is treated phenomenologically, following similar treatments of interfering amplitudes in three-body hadronic decays~\cite{Xie:2016evi,Roca:2020lyi,Toledo:2020zxj,Wang:2024fsz}.
The treatment of these parameters in the different fitting schemes is discussed in Sec.~\ref{sec:Numerical results}.

We evaluate the $S$-wave scattering amplitudes in the coupled channels $\pi^+\pi^-$, $\pi^0\pi^0$, $K^+K^-$, $K^0\bar K^0$, and $\eta\eta$, labeled $1$ through $5$ in this order.
The normalization of the identical meson states follows the convention specified above.
Within the chiral unitary approach, the scattering matrix is obtained by solving the Bethe--Salpeter equation with on-shell factorization~\cite{Oset:1997it,Nacher:1999vg,Oset:2001cn},
\begin{equation}
T(s)=\left[1-V(s)G(s)\right]^{-1}V(s),
\label{eq:neutral-scattering-matrix}
\end{equation}
where $V(s)$ is the interaction kernel and $G(s)$ is the diagonal matrix of two-meson loop functions.

We use the leading-order chiral interaction adopted in Ref.~\cite{Wang:2025kcy}.
For the channel ordering specified above, the independent elements of $V(s)$ read~\cite{Liang:2014tia,Ahmed:2020qkv}
\begin{equation}
\begin{aligned}
&V_{11}=-\frac{s}{2f^2}, \quad V_{12}=-\frac{s-m_\pi^2}{\sqrt{2}f^2}, \quad V_{13}=-\frac{s}{4f^2},\\
&V_{14}=-\frac{s}{4f^2}, \quad V_{15}=-\frac{m_\pi^2}{3\sqrt{2}f^2}, \quad V_{22}=-\frac{m_\pi^2}{2f^2},\\
&V_{23}=-\frac{s}{4\sqrt{2}f^2}, \quad V_{24}=-\frac{s}{4\sqrt{2}f^2}, \quad V_{25}=-\frac{m_\pi^2}{6f^2},\\
&V_{33}=-\frac{s}{2f^2}, \quad V_{34}=-\frac{s}{4f^2},\\
&V_{35}=-\frac{9s-6m_\eta^2-2m_\pi^2}{12\sqrt{2}f^2}, \quad V_{44}=-\frac{s}{2f^2},\\
&V_{45}=-\frac{9s-6m_\eta^2-2m_\pi^2}{12\sqrt{2}f^2},\\
&V_{55}=-\frac{16m_K^2-7m_\pi^2}{18f^2}.
\end{aligned}
\label{eq:neutral-chiral-kernel}
\end{equation}
Here, $f=93~\mathrm{MeV}$ is the pion decay constant, and $m_\pi$, $m_K$, and $m_\eta$ denote the pion, kaon, and $\eta$ meson masses, respectively.
The remaining matrix elements follow from $V_{ji}=V_{ij}$.

The loop functions $G_i(s)$ enter both the production amplitudes in Eqs.~\eqref{eq:neutral-t1} and \eqref{eq:neutral-t2} and the scattering matrix in Eq.~\eqref{eq:neutral-scattering-matrix}.
They form the diagonal matrix
\begin{equation}
G(s)=\operatorname{diag}\left[G_1(s),G_2(s),G_3(s),G_4(s),G_5(s)\right].
\label{eq:neutral-loop-matrix}
\end{equation}
We retain the physical charged and neutral meson masses in the loop functions.
For channel $i$, the two meson masses are denoted by $m_{i1}$ and $m_{i2}$.
The corresponding center-of-mass momentum is
\begin{equation}
q_i(s)=\frac{\lambda^{1/2}(s,m_{i1}^2,m_{i2}^2)}{2\sqrt{s}},
\label{eq:neutral-cm-momentum}
\end{equation}
where \(\lambda(x,y,z)=x^2+y^2+z^2-2xy-2xz-2yz\) denotes the Källén function.
The two-meson loop functions are evaluated using dimensional regularization with the renormalization scale fixed at $\mu=0.60~\mathrm{GeV}$~\cite{Duan:2020vye,Wang:2021ews,Wang:2021kka}.
Writing $q_i\equiv q_i(s)$ and $\Delta_i=m_{i2}^2-m_{i1}^2$, the loop function takes the form~\cite{Gamermann:2006nm,Gamermann:2007fi}
\begin{equation}
\begin{aligned}
G_i(s)={}&\frac{1}{16\pi^2}\Bigg\{a_i(\mu)+\ln\frac{m_{i1}^2}{\mu^2}+\frac{s+\Delta_i}{2s}\ln\frac{m_{i2}^2}{m_{i1}^2}\\
&+\frac{q_i}{\sqrt{s}}\left[\ln\frac{s-\Delta_i+2q_i\sqrt{s}}{-s+\Delta_i+2q_i\sqrt{s}}+\ln\frac{s+\Delta_i+2q_i\sqrt{s}}{-s-\Delta_i+2q_i\sqrt{s}}\right]\Bigg\}.
\end{aligned}
\label{eq:neutral-loop-dr}
\end{equation}
Here, $a_i(\mu)$ is the dimensionless subtraction constant for channel $i$.
The square roots and logarithms are evaluated on the physical sheet with the prescription $s\to s+i\epsilon$, where $\epsilon$ is a positive infinitesimal.

To reduce the number of free parameters, we determine the subtraction constants $a_i(\mu)$ by matching the dimensionally regularized loop functions to those evaluated with a three-momentum cutoff at the respective channel thresholds, following the matching procedure discussed in Refs.~\cite{Oset:2001cn,Montana:2022inz,Liang:2023ekj,Wang:2024yzb}.
We use a common cutoff $q_{\max}=0.60~\mathrm{GeV}$ for all five channels and set the renormalization scale to $\mu=q_{\max}$.
For the given meson masses and fixed scales, the matching condition determines each subtraction constant, so the loop functions introduce no additional fit parameters.
The two prescriptions therefore give the same value of the loop function at each channel threshold.
We subsequently use the dimensionally regularized expressions throughout the calculation.

With the production and rescattering contributions contained in $t(s)$, the full $S$-wave decay amplitude takes the form
\begin{equation}
\mathcal{A}=\left(\epsilon_{\psi(3686)}\cdot\epsilon_{J/\psi}^{*}\right)t(s),
\label{eq:neutral-full-amplitude}
\end{equation}
where $\epsilon_{\psi(3686)}$ and $\epsilon_{J/\psi}$ denote the polarization vectors of the initial $\psi(3686)$ and the final $J/\psi$, respectively.

We denote the four-momentum of the final $J/\psi$ by $p_1$ and those of the two neutral pions by $p_2$ and $p_3$.
The two-particle invariant masses are defined by $M_{ij}^2=(p_i+p_j)^2$, with $M_{23}=M_{\pi^0\pi^0}$.
The dipion invariant mass distribution is obtained by integrating over $M_{13}$ at fixed $M_{23}$~\cite{ParticleDataGroup:2026mpi},
\begin{equation}
\frac{d\Gamma}{dM_{23}}=\frac{1}{2}\int_{M_{13}^{\min}}^{M_{13}^{\max}}dM_{13}\,\frac{M_{13}M_{23}}{8(2\pi)^3m_{\psi(3686)}^3}\,\overline{|\mathcal{A}|^2}.
\label{eq:neutral-mass-spectrum}
\end{equation}
Here, $\overline{|\mathcal{A}|^2}$ denotes the squared amplitude averaged over the initial spin and summed over the final $J/\psi$ polarizations.
The factor $1/2$ accounts for the two identical neutral pions when the integration covers the full kinematic interval.

At a given $M_{23}$, the integration limits are~\cite{ParticleDataGroup:2026mpi}
\begin{equation}
\begin{aligned}
\left(M_{13}^{\min}\right)^2&=(E_1^*+E_3^*)^2-\left[\sqrt{(E_1^*)^2-m_{J/\psi}^2}+\sqrt{(E_3^*)^2-m_{\pi^0}^2}\right]^2,\\
\left(M_{13}^{\max}\right)^2&=(E_1^*+E_3^*)^2-\left[\sqrt{(E_1^*)^2-m_{J/\psi}^2}-\sqrt{(E_3^*)^2-m_{\pi^0}^2}\right]^2,
\end{aligned}
\label{eq:neutral-integration-limits}
\end{equation}
where $E_1^*$ and $E_3^*$ are the energies of the $J/\psi$ and pion 3 in the rest frame of the neutral pion pair,
\begin{equation}
E_1^*=\frac{m_{\psi(3686)}^2-M_{23}^2-m_{J/\psi}^2}{2M_{23}}, \quad E_3^*=\frac{M_{23}^2-m_2^2+m_3^2}{2M_{23}}.
\label{eq:neutral-rest-frame}
\end{equation}

\section{Numerical results}\label{sec:Numerical results}

In this section, we analyze the invariant mass and angular distributions recently measured by the BESIII Collaboration for the decay $\psi(3686)\to J/\psi\,\pi^0\pi^0$~\cite{BESIII:2026dks}.
First, two fits to the $\pi^0\pi^0$ invariant mass distribution are performed.
To test the applicability of the model to the neutral channel, $r$ and $\phi$ are fixed to the values determined from our previous analysis of $\psi(3686)\to J/\psi\,\pi^+\pi^-$~\cite{Wang:2025kcy}, leaving the overall normalization $N$ as the only free parameter in Fit I.
In Fit II, all three parameters, $N$, $r$, and $\phi$, are allowed to vary simultaneously.

\begin{table}[htbp]
\centering
\renewcommand\tabcolsep{2.0mm}
\renewcommand{\arraystretch}{1.50}
\caption{Parameters for the fit to the $\pi^0\pi^0$ invariant mass distribution in Fit I.
The fixed values of $r=V_2/V_1$ and $\phi$ are determined from the central values reported in Ref.~\cite{Wang:2025kcy}.}
\begin{tabular*}{70mm}{@{\extracolsep{\fill}}ll}
\toprule[1.00pt]
\toprule[1.00pt]
Parameter & Value \\
\hline
$N$ & $(3.24\pm0.02)\times10^4$ \\
$r$ & $25.77\times10^3$ (fixed) \\
$\phi$ (rad) & $0.48\times10^{-1}$ (fixed) \\
\hline
$\chi^2/\mathrm{d.o.f.}$ & $83.87/(55-1)=1.55$ \\
\bottomrule[1.00pt]
\bottomrule[1.00pt]
\end{tabular*}
\label{tab:scheme1}
\end{table}

\begin{figure}[htbp]
\centering
\includegraphics[width=0.8\linewidth]{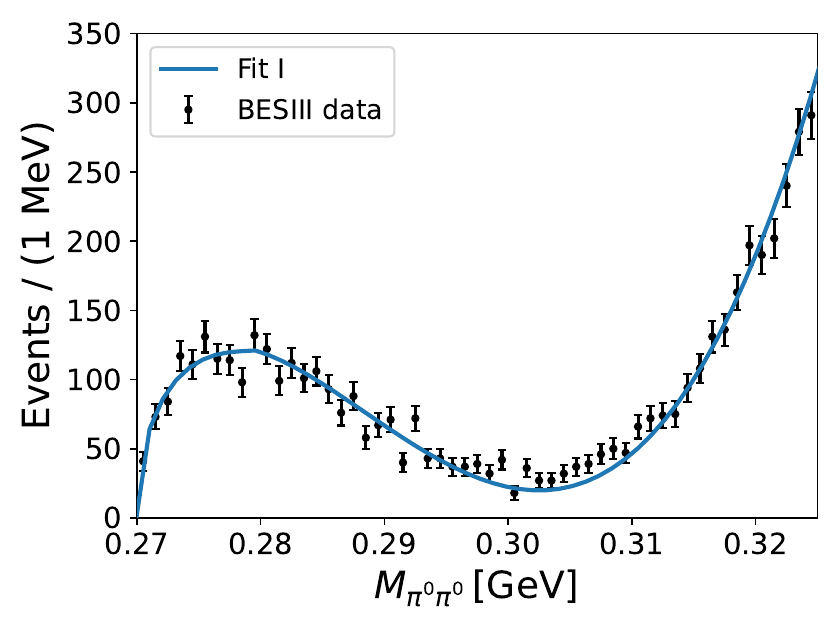}
\caption{The $\pi^0\pi^0$ invariant mass distribution for $\psi(3686)\to J/\psi\,\pi^0\pi^0$ in Fit I.
The solid line is calculated using the fitted normalization $N$ and the fixed values of $r$ and $\phi$ listed in Table~\ref{tab:scheme1}.
The data points are from the BESIII Collaboration~\cite{BESIII:2026dks}.}
\label{fig3_scheme1}
\end{figure}

In Fit I, $r=V_2/V_1=25.77\times10^3$ and $\phi=0.48\times10^{-1}~\mathrm{rad}$ are fixed using the central values reported in Ref.~\cite{Wang:2025kcy}.
The fitted normalization $N$ and the corresponding $\chi^2/\mathrm{d.o.f.}$ are listed in Table~\ref{tab:scheme1}, and the resulting invariant mass distribution is shown in Fig.~\ref{fig3_scheme1}.
With only the overall normalization adjusted, the theoretical result describes the experimental data well, apart from a small deviation in the interval $M_{\pi^0\pi^0}=0.30$$\sim$$0.31~\mathrm{GeV}$.
This agreement indicates that the same theoretical framework can describe both the charged and neutral decay channels.

\begin{table}[htbp]
\centering
\renewcommand\tabcolsep{2.0mm}
\renewcommand{\arraystretch}{1.50}
\caption{Parameters obtained from the fit to the $\pi^0\pi^0$ invariant mass distribution in Fit II.}
\begin{tabular*}{70mm}{@{\extracolsep{\fill}}ll}
\toprule[1.00pt]
\toprule[1.00pt]
Parameter & Value \\
\hline
$N$ & $(3.11\pm0.04)\times10^4$ \\
$r$ & $(25.73\pm0.03)\times10^3$ \\
$\phi$ (rad) & $(0.59\pm0.02)\times10^{-1}$ \\
\hline
$\chi^2/\mathrm{d.o.f.}$ & $57.40/(55-3)=1.10$ \\
\bottomrule[1.00pt]
\bottomrule[1.00pt]
\end{tabular*}
\label{tab:scheme2}
\end{table}

\begin{figure}[htbp]
\centering
\includegraphics[width=0.8\linewidth]{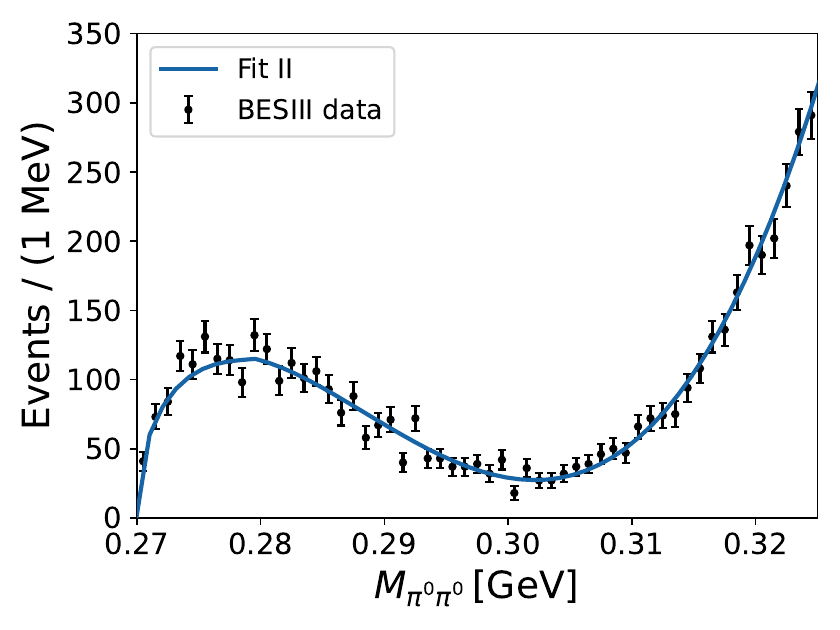}
\caption{The $\pi^0\pi^0$ invariant mass distribution for $\psi(3686)\to J/\psi\,\pi^0\pi^0$ in Fit II.
The solid line is calculated using the fitted parameters listed in Table~\ref{tab:scheme2}.
The data points are from the BESIII Collaboration~\cite{BESIII:2026dks}.}
\label{fig3_scheme2}
\end{figure}

We next perform Fit II, allowing all three parameters to vary.
The fitted parameters and the resulting invariant mass distribution are presented in Table~\ref{tab:scheme2} and Fig.~\ref{fig3_scheme2} respectively.
The fit improves, with $\chi^2/\mathrm{d.o.f.}$ decreasing from $1.55$ to $1.10$, and the theoretical curve closely follows nearly all of the experimental data points.
The fitted parameter values remain broadly similar to those in Fit I, supporting the stability of the model description.
The observed threshold enhancement is reproduced without introducing an additional resonance.
This result supports an interpretation of the structure in terms of final-state interactions rather than a new particle state.

As a supplementary test of the role of the phenomenological relative phase, we consider an alternative parametrization of the production sources.
Motivated by polynomial representations of amplitudes incorporating final-state interactions~\cite{Yao:2018tqn,Heuser:2025mnk}, we assign the two sources independent real coefficients that are linear in $s$.
The reduced decay amplitude is then written as
\begin{equation}
t(s)=N\left[(1+\alpha_1s)t_1(s)+r(1+\alpha_2s)t_2(s)\right],
\label{eq:neutral-scheme-three}
\end{equation}
where $N$ is an overall normalization constant, $r$ is the ratio of the constant terms of the two sources, and $\alpha_1$ and $\alpha_2$ are their respective slope parameters, with units of $\mathrm{GeV}^{-2}$.
All four parameters are real and are fitted to the same dipion mass spectrum, with $r$ allowed to take either sign.
The functions $t_1(s)$ and $t_2(s)$ remain unchanged, so the complex phases generated by the final-state interactions are retained.
This additional fit tests whether a linear energy dependence of the production coefficients can describe the data without introducing a separate relative phase.

\begin{table}[htbp]
\centering
\renewcommand\tabcolsep{2.0mm}
\renewcommand{\arraystretch}{1.50}
\caption{Parameters obtained from the fit to the $\pi^0\pi^0$ invariant mass distribution using the alternative production source parametrization in Eq.~\eqref{eq:neutral-scheme-three}.}
\begin{tabular*}{70mm}{@{\extracolsep{\fill}}ll}
\toprule[1.00pt]
\toprule[1.00pt]
Parameter & Value \\
\hline
$N$ & $(1.88\pm0.10)\times10^7$ \\
$r$ & $(123.85\pm0.01)\times10^2$ \\
$\alpha_1$ ($\mathrm{GeV}^{-2}$) & $(-555.02\pm0.05)\times10^{-2}$ \\
$\alpha_2$ ($\mathrm{GeV}^{-2}$) & $(2.45\pm0.03)\times10^{-1}$ \\
\hline
$\chi^2/\mathrm{d.o.f.}$ & $83.52/(55-4)=1.64$ \\
\bottomrule[1.00pt]
\bottomrule[1.00pt]
\end{tabular*}
\label{tab:scheme3}
\end{table}

\begin{figure}[htbp]
\centering
\includegraphics[width=0.8\linewidth]{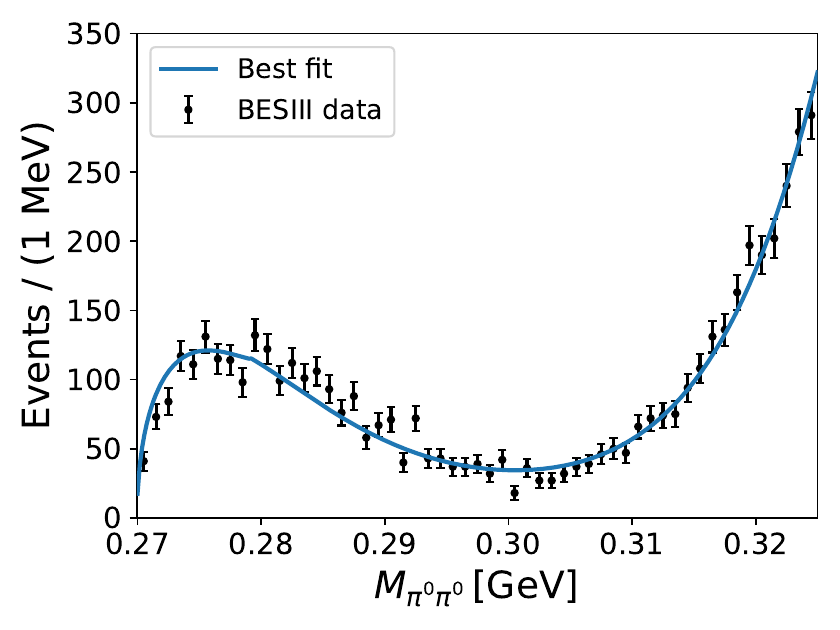}
\caption{The $\pi^0\pi^0$ invariant mass distribution for $\psi(3686)\to J/\psi\,\pi^0\pi^0$ obtained with the alternative production source parametrization in Eq.~\eqref{eq:neutral-scheme-three}.
The solid line is calculated using the fitted parameters listed in Table~\ref{tab:scheme3}.
The data points are from the BESIII Collaboration~\cite{BESIII:2026dks}.}
\label{fig3_scheme3}
\end{figure}

The fitted parameters and the resulting invariant mass distribution are presented in Table~\ref{tab:scheme3} and Fig.~\ref{fig3_scheme3}, respectively.
The fit gives $\chi^2/\mathrm{d.o.f.}=83.52/(55-4)=1.64$, indicating a poorer description than Fit II with the phenomenological relative phase, despite the additional free parameter.
The deviations between the theoretical curve and the data are most pronounced near threshold.
Nevertheless, the observed threshold enhancement is still reproduced through final-state interactions, showing that this alternative parametrization of the production sources remains viable for describing the qualitative structure of the spectrum.

The polarization structure in Eq.~\eqref{eq:neutral-full-amplitude} allows the two neutral pions to be produced in either an $S$-wave or a $D$-wave.
A pure dipion $S$-wave gives a flat distribution in $\cos\theta_{\pi^0}$.
Here, $\theta_{\pi^0}$ is the angle between the three-momentum of pion 3 in the dipion rest frame and that of the dipion system in the $\psi(3686)$ rest frame.
To describe the angular distribution measured by the BESIII Collaboration~\cite{BESIII:2026dks}, we include a $D$-wave contribution in the decay amplitude.

For the $D$-wave, we retain the kinematic factor obtained from the tree-level projection of the leading chiral interaction, as used in studies of heavy quarkonium dipion transitions~\cite{Chen:2015jgl,Chen:2016mjn,Chen:2019hmz,Chen:2024byl}.
As in the $S$ wave, we allow the real production coefficient to depend linearly on $s$.
The reduced $D$-wave amplitude for the neutral channel then reads
\begin{equation}
t_D(s)=\frac{2g_D}{3f^2}(1+\beta \,s)q_J^2(s)\,\sigma_{\pi^0}^2(s),
\label{eq:neutral-d-wave}
\end{equation}
where $g_D$ is a real coupling constant that sets the overall strength of the $D$-wave source.
The real parameter $\beta$, with units of $\mathrm{GeV}^{-2}$, controls the linear dependence of the production coefficient on $s$.
The magnitude of the $J/\psi$ three-momentum in the $\psi(3686)$ rest frame and the pion velocity factor in the dipion rest frame are given by
\begin{equation}
q_J(s)=\frac{\lambda^{1/2}\!\left(m_{\psi(3686)}^2,m_{J/\psi}^2,s\right)}{2m_{\psi(3686)}}, \sigma_{\pi^0}(s)=\sqrt{1-\frac{4m_{\pi^0}^2}{s}}.
\label{eq:neutral-recoil-momentum}
\end{equation}
Combining the contributions from the $S$ and $D$ waves, we obtain the total decay amplitude
\begin{equation}
\mathcal{A}=\left(\epsilon_{\psi(3686)}\cdot\epsilon_{J/\psi}^{*}\right)\left[t(s)+t_D(s)P_2(\cos\theta_{\pi^0})\right],
\label{eq:neutral-sd-amplitude}
\end{equation}
where $P_2(\cos\theta_{\pi^0})=(3\cos^2\theta_{\pi^0}-1)/2$ is the second Legendre polynomial.

\begin{figure}[htbp]
\centering
\begin{minipage}{0.9\columnwidth}
\centering
\includegraphics[width=\linewidth]{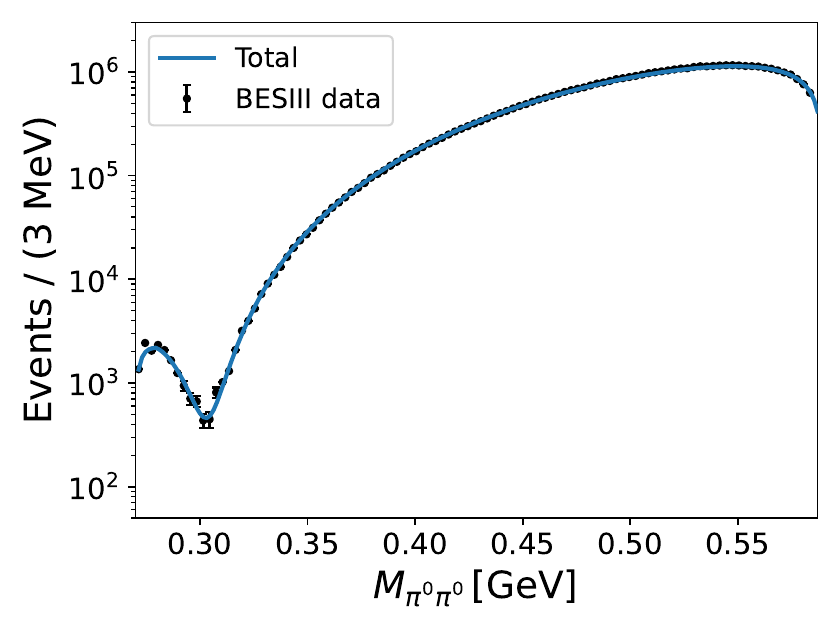}
\end{minipage}
\begin{minipage}{0.9\columnwidth}
\centering
\includegraphics[width=\linewidth]{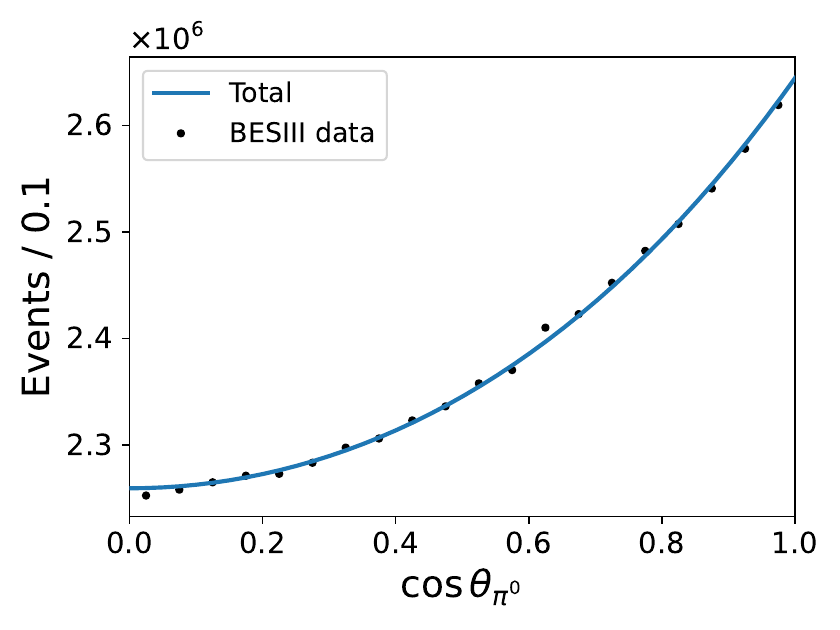}
\end{minipage}
\caption{The full $\pi^0\pi^0$ invariant mass distribution (upper panel) and the corresponding $\cos\theta_{\pi^0}$ angular distribution (lower panel) for $\psi(3686)\to J/\psi\,\pi^0\pi^0$, where $\theta_{\pi^0}$ is the angle between the $\pi^0$ momentum in the $\pi^0\pi^0$ rest frame and the dipion momentum in the $\psi(3686)$ rest frame.
The data points are from the BESIII Collaboration~\cite{BESIII:2026dks}.}
\label{fig4}
\end{figure}

The experimental data presented for the full invariant mass and angular distributions in Ref.~\cite{BESIII:2026dks} do not include a complete set of uncertainties, so a conventional $\chi^2$ fit would require additional assumptions about these uncertainties.
Moreover, the much larger event counts at higher dipion masses would cause an unweighted least-squares fit to be dominated by that region.
We therefore adopt a weighted fitting criterion that gives greater emphasis to the low-mass region, with the results shown in Fig.~\ref{fig4}.
The fit reproduces the enhancement near the $\pi^0\pi^0$ threshold and also provides a good description of the mass spectrum at higher invariant masses.
The angular distribution is well described by the combined $S$- and $D$-wave amplitude, as shown in the lower panel of Fig.~\ref{fig4}.
The simultaneous description of these distributions supports an interpretation of the threshold structure in terms of final-state interactions, with the $D$-wave contribution accounting for the observed angular dependence.

\section{Summary}\label{sec:Summary}

In this work, we have extended our study of $\psi(3686)\to J/\psi\,\pi^+\pi^-$ to $\psi(3686)\to J/\psi\,\pi^0\pi^0$, examining both the threshold structure and the pion angular distribution.
The calculation combines two production sources with coupled-channel $S$-wave final-state interactions in the chiral unitary approach.
Keeping the relative strength and phase determined from the charged channel, an overall normalization adjustment gives a satisfactory description of the peak and dip in the neutral channel, with $\chi^2/\mathrm{d.o.f.}=1.55$ in Fit I.
Allowing the relative strength and phase to vary in Fit II improves the fit quality to $\chi^2/\mathrm{d.o.f.}=1.10$.
These results support a common production and rescattering mechanism in the charged and neutral dipion channels.

Beyond this baseline description, we have also tested real production coefficients that are linear in the dipion invariant mass squared.
This parametrization reproduces the enhancement but gives a poorer description of the threshold region, with $\chi^2/\mathrm{d.o.f.}=1.64$.
Extending this parametrization to include a dipion $D$-wave term gives a good simultaneous description of the full mass spectrum and the angular distribution.
The combined analysis shows that the interference between the production amplitudes together with final-state interactions can reproduce the threshold structure without an additional resonance, while the $D$-wave contribution accounts for the observed angular dependence.

\vfil
\section*{Acknowledgements}

This work is supported by the National Natural Science Foundation of China under Grant No.~12665021; by the Natural Science Foundation of Guizhou Province under Grant No.~MS [2026]-188; by the Natural Science Special Research Foundation of Guizhou University under Grant No.~2024028; and by the Guizhou Provincial Major Scientific and Technological Program under Grant No.~XKBF (2025)010 (Z.Y.W).
This work is also supported by the National Natural Science Foundation of China under Grant Nos. 12335001 and 12247101, the `111 Center' under Grant No. B20063, the Natural Science Foundation of Gansu Province (No. 26RCKA012 and No. 25JRRA799),  the fundamental Research Funds for the Central Universities (No. lzujbky-2023-stlt01), and Lanzhou City High-Level Talent Funding.

\addcontentsline{toc}{section}{References}

\end{document}